\documentclass[pdflatex,sn-basic,Numbered]{sn-jnl}

\usepackage{makecell}%

\usepackage{graphicx}%
\usepackage{multirow}%
\usepackage{amsmath,amssymb,amsfonts}%
\usepackage{amsthm}%
\usepackage[title]{appendix}%
\usepackage{xcolor}%
\usepackage{textcomp}%
\usepackage{manyfoot}%
\usepackage{booktabs}%
\usepackage{algorithm}%
\usepackage{algorithmicx}%
\usepackage{algpseudocode}%
\usepackage{listings}%

\begin{document}

\title[VS Segmentation Failure Modes]{Evaluating Failure Modes in Automated Vestibular Schwannoma Segmentation}

\author*[1]{\fnm{Yauheniya} \sur{Makarevich}}\email{y.makarevich@lumc.nl}
\author[2,3]{\fnm{Larissa} \sur{Nagtegaal}}\nomail
\author[3]{\fnm{Nick P.} \sur{de Boer}}\nomail
\author[3]{\fnm{Erik F.} \sur{Hensen}}\nomail

\author[1,4]{\fnm{Yunjie} \sur{Chen}}\nomail
\author[3]{\fnm{Olaf M.} \sur{Neve}}\nomail

\author[2]{\fnm{Berit M.} \sur{Verbist}}\nomail

\equalcont{Shared senior authorship.}

\author[1]{\fnm{Marius} \sur{Staring}}\nomail

\equalcont{Shared senior authorship.}

\affil*[1]{\orgdiv{Division of Image Processing, Department of Radiology}, \orgname{Leiden University Medical Center}, \orgaddress{\city{Leiden}, \country{The Netherlands}}}
\affil[2]{\orgdiv{Department of Radiology}, \orgname{Leiden University Medical Center}, \orgaddress{\city{Leiden}, \country{The Netherlands}}}
\affil[3]{\orgdiv{Department of Otorhinolaryngology and Head \& Neck Surgery}, \orgname{Leiden University Medical Center}, \orgaddress{\city{Leiden}, \country{The Netherlands}}}
\affil[4]{\orgdiv{UCL Hawkes Institute}, \orgname{University College London}, \orgaddress{\city{London}, \country{UK}}}
 

\abstract{

\textbf{Purpose:} Volumetric measurement of vestibular schwannoma (VS) on serial MRI is more sensitive to growth than linear diameters, but manual segmentation is labour-intensive.
Before automatic segmentation tools are used in routine care with minimal review, we need to understand which tumour or scan characteristics are associated with failure, how often outputs need correction, and how often corrections are clinically significant.

\textbf{Methods:} We retrospectively evaluated an in-house nnU-Net model on 1233 contrast-enhanced T1-weighted scans from 339 patients across 30 hospitals.
Three observers reviewed and corrected the segmentations, graded each correction as minor, medium or major, and a senior radiologist validated a stratified subset.
We quantified the frequency, severity and time of corrections and their effect on volume and diameter, and identified the characteristics associated with correction.

\textbf{Results:} While 50.2\% of the 1233 scans required manual correction, most corrections were minor. The median whole-tumour absolute relative volume error among corrected scans was 3.7\%, and only 3.3\% of scans changed in volume by more than 20\%.
The maximum diameter changed by more than 2~mm in 2.7\% of scans.
Review and correction took a mean of 2.25~minutes per scan.
We identified tumour size and cystic composition as the tumour characteristics most strongly associated with correction, while three-dimensional acquisition and finer in-plane resolution were also associated with more frequent correction.

\textbf{Conclusion:} The automated VS segmentation model is a reliable tool, requiring only minor refinements in most cases.
We identified specific failure modes with cystic tumours and atypical anatomy to  provide a clear roadmap for future optimisation and clinical integration.
}

\keywords{Vestibular schwannoma, segmentation, nnU-Net, quality control, human-in-the-loop}

\maketitle

\section{Introduction}\label{intro}

Vestibular schwannoma (VS) is a benign tumour that arises from the vestibulocochlear nerve, most commonly causing hearing loss, tinnitus and balance problems~\citep{carlsonVestibularSchwannomas2021}.
Growth typically starts within the internal auditory canal (IAC) before extending to the cerebellopontine angle (CPA), where larger tumours may cause brainstem compression, cerebellar compression or hydrocephalus.
Current management strategies include microsurgery, radiotherapy and a conservative `wait-and-scan' approach, in which the tumour is monitored and treated only if it grows.
As symptom severity does not reliably reflect tumour size, this monitoring requires repeated magnetic resonance imaging (MRI) scans~\citep{carlsonVestibularSchwannomas2021}.
Contrast-enhanced T1-weighted (ceT1) MRI is the gold standard for initial diagnosis and remains common for follow-up, although high-resolution T2-weighted (hrT2) MRI is increasingly used for monitoring, as it avoids repeated gadolinium exposure~\citep{goldbrunnerEANOGuidelineDiagnosis2020,carlsonVestibularSchwannomas2021}.

On these scans, VS size has traditionally been measured as the maximal linear diameter, although the exact dimension and imaging plane vary across centres~\citep{leeMagneticResonanceImaging2026}.
However, linear measurements can be misleading, as they tend to miss asymmetric growth and are sensitive to tumour orientation~\citep{leesNaturalHistorySporadic2018}.
Volumetric measurements have therefore gained popularity as they are more responsive to subtle growth and capture tumour size in all dimensions~\citep{leesNaturalHistorySporadic2018,leeMagneticResonanceImaging2026}.
Volumetry, though, requires manual slice-by-slice segmentation, which is labour-intensive, taking from under 2 to more than 20~minutes per scan, and up to 30~minutes for post-operative and cystic cases, which makes the workload unpredictable~\citep{kujawaDeepLearningAutomatic2024}.

Deep learning offers a way to reduce this workload.
In radiotherapy, deep learning tools for contouring organs at risk in the head and neck region and the thorax are already used in routine clinical practice, although their contours are still reviewed and edited~\citep{brouwerAssessmentManualAdjustment2020,vaassenRealworldAnalysisManual2022}.
For VS, segmentation models agree closely with manual segmentation on multi-centre routine MRI~\citep{neveFullyAutomated3D2022,kujawaDeepLearningAutomatic2024}, but overall agreement can hide individual failures: over-contouring of small intracanalicular tumours, vessels included in the segmentation and missed peritumoural cysts~\citep{wijethilakeLongitudinalVestibularSchwannoma2026}.
Before VS segmentation tools can be adopted with minimal review in routine care, we need to understand their failure modes.
It remains unclear which tumour characteristics or scan properties are associated with segmentation failure, how often clinicians need to correct the automated output, and how often the corrections are clinically significant.
This study addresses these questions by evaluating a previously developed nnU-Net-based VS segmentation model~\citep{neveFullyAutomated3D2022} on 1233 routine ceT1 scans from 339 patients across 30 hospitals.
We quantified the frequency, severity and time of corrections and their effect on volume and diameter; we identified the characteristics associated with correction, to indicate which scans need closer review.

\section{Methods and materials}\label{methods}

This retrospective study was performed at the Leiden University Medical Center, a tertiary expert centre for VS care.

\subsection{Patients and data}\label{patient-data}

\begin{figure}[tb]
    \centering
    \includegraphics[]{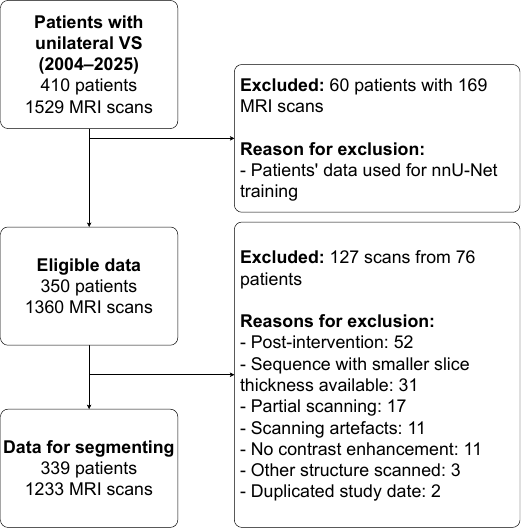}
    \caption{Scan inclusion flowchart}
    \label{fig:data-flowchart}
\end{figure}

A total of 410 patients with 1529 longitudinal ceT1 scans, acquired as part of routine follow-up, were collected across 30 hospitals in the Netherlands from 2004 to 2025.
Patients from a previous study were excluded~\citep{neveFullyAutomated3D2022}.
Patients with a single unilateral sporadic VS were included if they had at least one ceT1 scan that covered the whole tumour and had no other imaging issues; only pre-intervention scans were analysed (Fig.~\ref{fig:data-flowchart}).
When an examination had two ceT1 sequences available, we used the one with the smaller slice thickness.
The final cohort included 339 patients with 1233 ceT1 scans (1 to 13 per patient, median 3; Table~\ref{tab:dataset}), of which 848 had paired hrT2 scans available.

\begin{table}[!t]
\caption{Patient characteristics at baseline and MRI acquisition characteristics}\label{tab:dataset}%
\setlength\tabcolsep{4pt}%
\begin{tabular}{@{}ll@{\hspace{1em}}ll@{}}
\toprule
\multicolumn{2}{@{}c@{\hspace{1em}}}{Patients (\(n = 339\))} & \multicolumn{2}{c@{}}{Scans (\(n = 1233\))} \\
\cmidrule(r{1em}){1-2} \cmidrule{3-4}
Characteristic & Value & Characteristic & Value \\
\midrule
Age at baseline (years) & 55 (16--83) & No. of slices & 32 (9--248) \\
Follow-up time (months) & 24.3 (0.0--204.5) & Slice thickness (mm) & 1.40 (0.60--6.00) \\
Scans per patient & 3 (1--13) & In-plane resolution (mm) & 0.50 (0.23--1.17) \\
\textbf{Sex} &  & TE (ms) & 6.9 (1.7--35.0) \\
\quad Female & 162 (47.8\%) & TR (ms) & 400 (5--2200) \\
\quad Male & 177 (52.2\%) & Bandwidth (Hz/pixel) [\(n = 1174\)] & 150.0 (34.9--890.0) \\
\textbf{Tumour location} &  & \textbf{Field strength (T)} [\(n = 1231\)] &  \\
\quad Left & 189 (55.8\%) & \quad 0.5 & 3 (0.2\%) \\
\quad Right & 150 (44.2\%) & \quad 1.0 & 73 (5.9\%) \\
\textbf{Kanzaki grade} &  & \quad 1.5 & 904 (73.4\%) \\
\quad 0 (intrameatal) & 72 (21.2\%) & \quad 3.0 & 251 (20.4\%) \\
\quad 1 (\(>\)0--10~mm) & 59 (17.4\%) & \textbf{Acquisition type} &  \\
\quad 2 (\(>\)10--20~mm) & 77 (22.7\%) & \quad 2D & 564 (45.7\%) \\
\quad 3 (\(>\)20--30~mm) & 40 (11.8\%) & \quad 3D & 550 (44.6\%) \\
\quad 4 (\(>\)30--40~mm) & 69 (20.4\%) & \quad Unknown & 119 (9.7\%) \\
\quad 5 (\(>\)40~mm) & 22 (6.5\%) & \textbf{Manufacturer} &  \\
 &  & \quad Philips & 690 (56.0\%) \\
 &  & \quad Siemens & 444 (36.0\%) \\
 &  & \quad GE Medical Systems & 96 (7.8\%) \\
 &  & \quad Other & 3 (0.2\%) \\
\botrule
\end{tabular}
\footnotetext{Continuous data are medians (range); categorical data are \(n\) (\%). [\(n\)] marks variables available for fewer than all scans, and their percentages are of that \(n\). Baseline is each patient's earliest scan. TE = echo time, TR = repetition time, T = tesla}
\end{table}

\subsection{Study design}\label{study-design}

All scans were segmented using an in-house model trained with nnU-Net~\citep{neveFullyAutomated3D2022,isenseeNnUNetSelfconfiguringMethod2021}.
We split the data between three observers with experience in VS research (Y.M., PhD student, 1~year of experience; L.N., technical physician, 4.5~years; N.P.d.B., medical doctor, 8~years); every patient was allocated to one observer.
All corrections were performed in ITK-SNAP (version 4.4.0).

\begin{figure}[tb]
    \centering
    \includegraphics[width=0.95\textwidth]{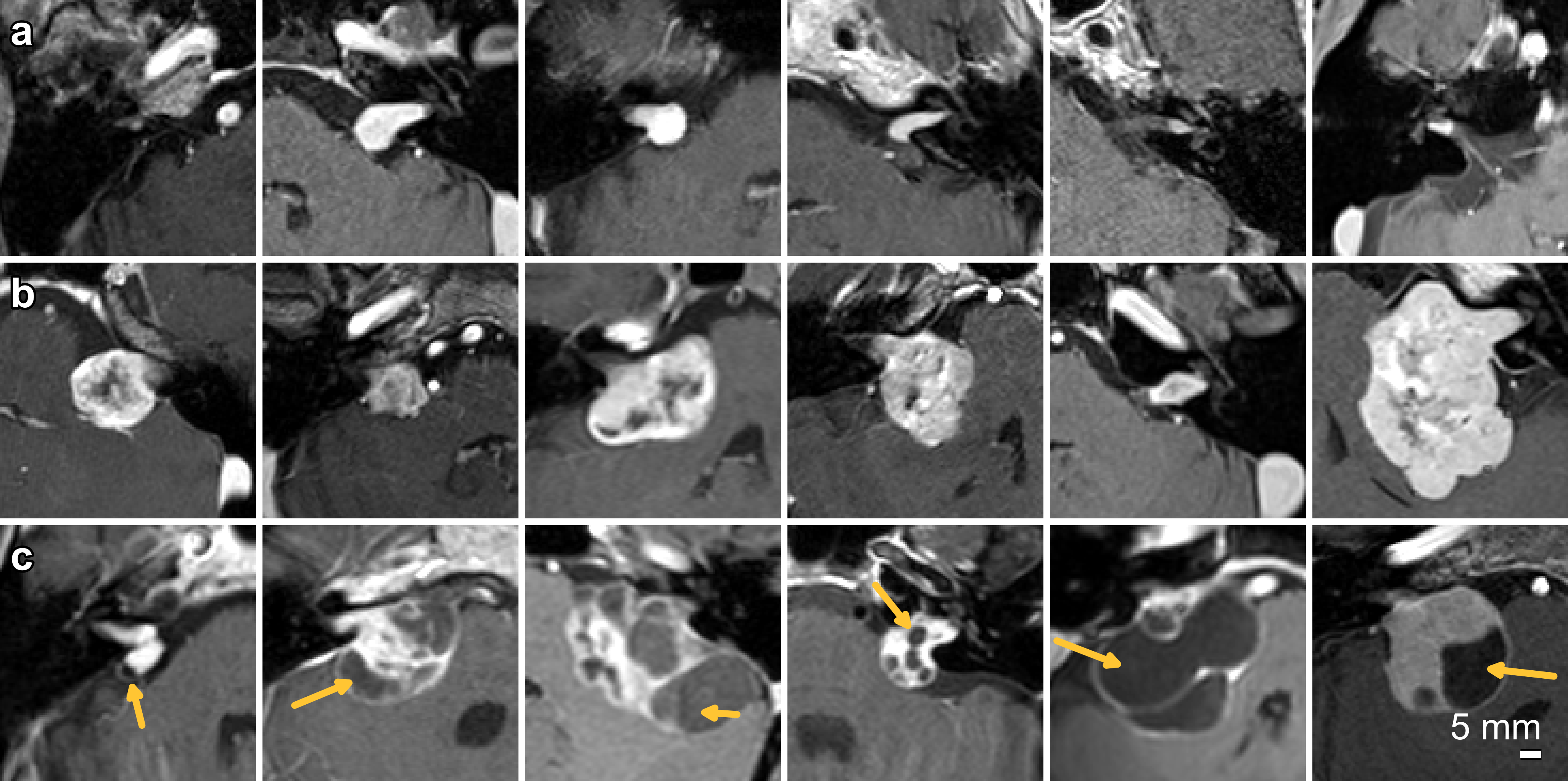}
    \caption{Homogeneous (row a), heterogeneous (row b) and cystic (row c) tumours. Arrows mark cystic regions}
    \label{fig:textures}
\end{figure}

First, observers classified the VS composition on each ceT1 scan as homogeneous, heterogeneous or cystic.
Homogeneous tumours enhance uniformly, and heterogeneous tumours show mixed internal signal.
Cystic tumours contain one or more well-defined fluid-filled cavities that are hypointense on ceT1; cysts at the tumour periphery show rim enhancement~\citep{piccirilloCysticVestibularSchwannoma2009} (Fig.~\ref{fig:textures}).
Second, observers performed manual correction of the segmentation on ceT1 only, if needed.
Each observer graded the segmentation as fully accepted or as needing a minor (slightly over- or under-segmented, with mostly correct tumour boundaries), medium (small tumour volume missing) or major (substantial tumour volume missing) correction.
The correction criteria were deliberately strict, reflecting the accuracy required for quantitative downstream tasks: tumour measurement, radiomics and growth modelling.
For each correction session, we logged the number of scans handled and the total time taken, covering review and refinement, and divided this time equally among the scans in the session to obtain the time per scan.
Timed sessions were available for 1010 of the 1233 scans, as the remaining sessions also contained scans that were later excluded; time was summarised as the mean and standard deviation (SD).

A senior head and neck radiologist (B.M.V.) with 25~years of experience supervised the observers and participated in meetings to discuss complex cases.
To validate the observers' performance, the radiologist double-checked an approximately 10\% subset of the data (\(n = 120\)), drawn at random from corrected and non-corrected scans in a planned 75:25 ratio to oversample corrections.
The radiologist was blinded to whether each scan had been corrected and to which observer had reviewed it.
Time per scan, including comments, was recorded, excluding the practice scans at the start of each session.
The review used ceT1 and, where available, hrT2 scans for reference, with the radiologist assigning an acceptance grade for segmentation (fully accepted; satisfactory, may require minor corrections; not accepted).
Segmentations that were not accepted were returned to the observers, who revised them based on the radiologist's comments.
To avoid introducing the radiologist's judgement as an additional source of variation, all analyses used the observers' segmentations before these revisions.

\subsection{Collected metrics}\label{collected-metrics}
Agreement between the initial and corrected segmentations was quantified with the Dice similarity coefficient (DSC), the relative volume error (RVE, the corrected minus the initial volume as a percentage of the corrected volume; negative values indicate overestimation) and the 95th percentile Hausdorff distance (HD95, in millimetres).
We took \(|\mathrm{RVE}| \leq 1\%\) as no volume change, \(\mathrm{RVE} < -1\%\) as overestimation and \(\mathrm{RVE} > 1\%\) as underestimation.
As the reference was obtained by editing the model output, these metrics quantify the magnitude of the correction rather than the accuracy of the model against an independent manual delineation.
Each metric was computed for the whole tumour, the intrameatal component (the portion within the IAC), and the extrameatal component (the portion extending into the CPA).
To characterise how corrections shifted the boundary between components, we additionally measured its displacement as the average symmetric surface distance (ASSD) between its initial and corrected positions.
Scans with a boundary ASSD above 2~mm were inspected visually to identify the location of the displacement.
To assess tumour size, we used an in-house tool to derive the maximum extrameatal tumour diameters parallel and perpendicular to the petrous bone~\citep{neveAutomated2DimensionalMeasurement2023a}.
On this basis, each scan was assigned a Kanzaki grade from 0 (intrameatal) to 5 (\(>\)40~mm) by its largest diameter on the corrected segmentation~\citep{kanzakiNewModifiedReporting2003}, with the ranges given in Table~\ref{tab:dataset}.
Clinically significant change was defined by the growth detection criteria of a 20\% change in tumour volume for three-dimensional (3D) measurements and a 2~mm change for two-dimensional (2D) measurements~\citep{leesNaturalHistorySporadic2018}, which we also applied to the intrameatal--extrameatal boundary ASSD.

\subsection{Statistical analysis}\label{statistical-analysis}

The primary outcome, whether a segmentation required manual correction, was analysed with mixed-effects logistic regression.
Every model included a patient-level random intercept to account for repeated scans.
To quantify clustering by patient, we computed the intraclass correlation coefficient (ICC) on the latent logistic scale from a model with only this random intercept.
Fixed effects in the primary model comprised scan acquisition factors (acquisition type, slice thickness, in-plane resolution, pixel bandwidth and number of slices), tumour size (Kanzaki grade) and the reviewing observer; tumour composition was added in a separate model.
Effect estimates are reported as odds ratios (OR) with 95\% confidence intervals (CI).
Continuous acquisition parameters were rescaled so that each OR corresponds to an increment of 1~mm in slice thickness, 0.1~mm in in-plane resolution, 10~slices in number of slices and 100~Hz/pixel in pixel bandwidth.
Scans with a missing acquisition type were assigned a separate `unknown' category, and scans with a missing pixel bandwidth (\(n = 59\)) were excluded from all regression models.
The primary model was checked for multicollinearity, overdispersion and residual uniformity with simulation-based diagnostics, and its stability by refitting it with five optimisers.
In sensitivity analyses, we refitted the primary model restricted to Kanzaki grades~0--3, where all three observers contributed scans, and with grades~4 and 5 merged, after testing whether they differed with a likelihood-ratio test.

The geometric agreement metrics (DSC, RVE, HD95) were modelled as secondary outcomes with linear mixed-effects models with the same fixed effects and patient random intercept as the primary model, fitted to corrected scans only, as non-corrected scans agree with their reference by definition (\(\mathrm{DSC} = 1\), \(\mathrm{RVE} = \mathrm{HD95} = 0\)) and would only reproduce the correction outcome.
To reduce skewness, the metrics were log-transformed as \(\log(1 - \mathrm{DSC})\), \(\log(1 + |\mathrm{RVE}|)\) and \(\log(1 + \mathrm{HD95})\), with \(1 - \mathrm{DSC}\) (the Dice error) floored at \(10^{-4}\) to keep the logarithm finite.
Coefficients were exponentiated and are reported as ratios of geometric means with Wald CIs and \(p\) values.
Residual diagnostics were inspected for each linear model.

Statistical significance was assessed at a two-sided \(\alpha\) of 0.05; no correction for multiple comparisons was applied.
Continuous variables are summarised either as means with SD or as medians with interquartile range (IQR).
All analyses were performed in R (version 4.6.1).

\section{Results}\label{results}

\subsection{Observers' review outcome}\label{observers-review-outcome}
Corrections were performed in 619 of 1233 scans (50.2\%), mostly minor, with a mean time of 2.25~minutes per scan (SD 1.86) including decision-making and editing (Table~\ref{tab:workload}).
Notably, correction times and rates differed substantially between observers.

\begin{table}[!t]
\caption{Workload and correction severity by observer}\label{tab:workload}%
\begin{tabular}{@{}lrrrrrr@{}}
\toprule
\multirowcell{2}[0pt][l]{Observer} & \multirowcell{2}[0pt][r]{Scans} & \multirowcell{2}[0pt][r]{Corrected,\\ \(n\) (\%)} & \multirowcell{2}[0pt][r]{Time per scan\\ (min)} & \multicolumn{3}{c@{}}{Severity (\%)} \\
\cmidrule(l){5-7}
 & & & & Minor & Medium & Major \\
\midrule
Observer 1 & 562 & 315 (56.0\%) & 2.93 \(\pm\) 2.48 & 38.3 & 12.6 & 5.2 \\
Observer 2 & 484 & 257 (53.1\%) & 1.84 \(\pm\) 0.72 & 25.2 & 21.1 & 6.8 \\
Observer 3 & 187 & 47 (25.1\%) & 1.68 \(\pm\) 1.66 & 11.8 & 6.4 & 7.0 \\
Total & 1233 & 619 (50.2\%) & 2.25 \(\pm\) 1.86 & 29.1 & 15.0 & 6.1 \\
\botrule
\end{tabular}
\footnotetext{Time per scan is the mean \(\pm\) SD over the 1010 timed scans (402, 424 and 184 for Observers~1--3) and covers assessment and any correction. Severity percentages are of all scans reviewed by each observer. SD = standard deviation}
\end{table}

\subsection{Radiologist review outcomes}\label{radiologist-review-outcomes}

Of the 120 quality-check segmentations, 92.5\% were classified as accepted (80.8\% fully accepted and 11.7\% satisfactory), while 7.5\% (\(n = 9\)) were graded as not accepted.
Acceptance was similar for non-corrected (29 of 31, 93.5\%) and corrected segmentations (82 of 89, 92.1\%).
On a timed subset of 106 scans, a median of 40~seconds (IQR 30--60) was required to assess whether each segmentation was acceptable and to suggest corrections.

\subsection{Correction metrics}\label{correction-metrics}

\begin{figure}[!b]
  \centering
  \includegraphics[width=0.95\textwidth]{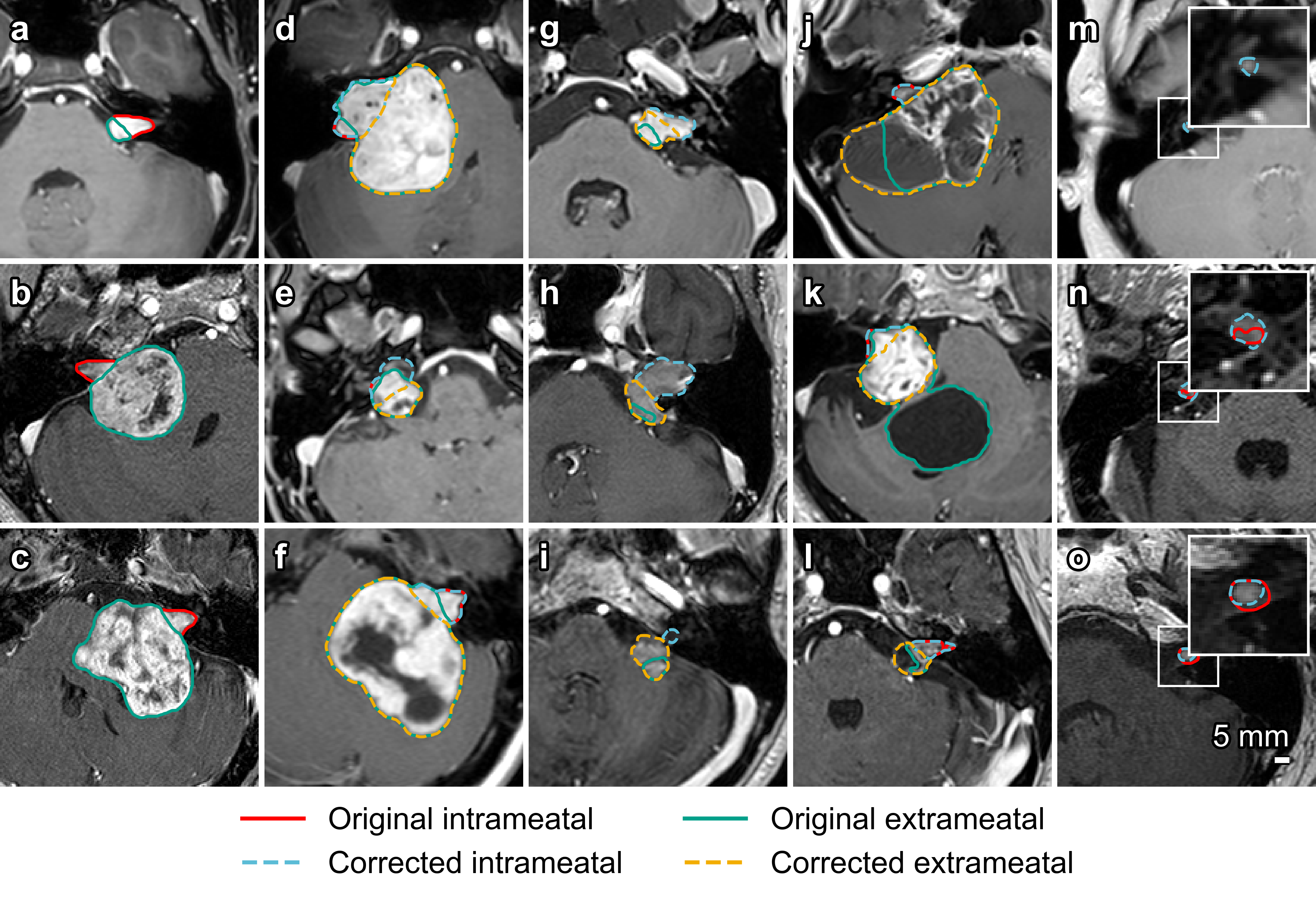}
  \caption{Representative segmentations and failure modes. (a--c) Correct segmentation; (d--f) misplaced intrameatal--extrameatal boundary; (g--i) atypical shape; (j--l) incorrect cystic component; (m--o) fully intrameatal tumours, with insets showing detailed views of the segmentation (2\(\times\) magnification)}
  \label{fig:error_types}
\end{figure}

The mean DSC was 0.955 (SD 0.089; median 0.975) for the whole tumour and slightly lower for the intrameatal and extrameatal components (0.919 and 0.926; Table~\ref{tab:metrics}).
Volumetric changes were mostly small, with a mean whole-tumour \(|\mathrm{RVE}|\) of 7.9\% (SD 19.2\%; median 3.7\%), consistent with previously reported inter-observer variability~\citep{neveFullyAutomated3D2022}, and only 3.3\% of scans changing by more than 20\%.
Errors were predominantly overestimations (29.0\% of scans against 12.2\% underestimations).
Representative failure modes are shown in Fig.~\ref{fig:error_types}, including atypical shapes (panels g--i) and fully intrameatal tumours (panels m--o).
Diameters rarely changed (Table~\ref{tab:metrics}), and the maximum diameter changed by more than 2~mm in 33 scans (2.7\%).
The intrameatal--extrameatal boundary moved little, but its ASSD exceeded 2~mm in 18 scans (1.5\%).
On visual inspection, 15 of these 18 scans (7 patients) showed a widened or eroded IAC, which obscures the boundary between the components (Fig.~\ref{fig:error_types}d--f), and the remaining 3 scans (3 patients) were Kanzaki grade~1 tumours with an underestimated extrameatal component.
The correction added or removed an entire component in 15 scans (1.2\%).

\begin{table}[!t]
\caption{Geometric agreement between the model output and the observer's correction}\label{tab:metrics}%
\setlength\tabcolsep{4pt}%
\begin{tabular}{@{}lrrr@{}}
\toprule
Metric & Whole & Intrameatal & Extrameatal \\
\midrule
Scans with available metrics (\(n\)) & 619 & 616 & 546 \\
\textbf{Overlap and distance} &  &  &  \\
\quad Mean DSC (\(\pm\) SD) & 0.955 \(\pm\) 0.089 & 0.919 \(\pm\) 0.157 & 0.926 \(\pm\) 0.179 \\
\quad Median DSC & 0.975 & 0.966 & 0.979 \\
\quad Median HD95 (mm) (IQR) & 0.50 (0.00--0.78) & 0.39 (0.00--0.83) & 0.50 (0.00--0.90) \\
\textbf{Volume} &  &  &  \\
\quad Mean \(|\mathrm{RVE}|\) (\%) (\(\pm\) SD) & 7.9 \(\pm\) 19.2 & 11.8 \(\pm\) 19.0 & 11.6 \(\pm\) 28.5 \\
\quad Median \(|\mathrm{RVE}|\) (\%) & 3.7 & 4.8 & 3.4 \\
\quad \(|\mathrm{RVE}| > 20\%\), \(n\) (\%) & 41 (3.3\%) & 106 (8.6\%) & 60 (4.9\%) \\
\textbf{Diameter} &  &  &  \\
\quad Mean change in paral.\ diam.\ (mm) (\(\pm\) SD) & -- & -- & 0.13 \(\pm\) 1.34 \\
\quad Mean change in perp.\ diam.\ (mm) (\(\pm\) SD) & -- & -- & \(-0.19\) \(\pm\) 1.36 \\
\quad Change in max.\ diam.\ \(>\)2~mm, \(n\) (\%) & -- & -- & 33 (2.7\%) \\
\quad Change in Kanzaki grade, \(n\) (\%) & -- & -- & 13 (1.1\%) \\
\textbf{Intrameatal--extrameatal boundary} &  &  &  \\
\quad Median ASSD (mm) (IQR) & 0.01 (0.00--0.07) & -- & -- \\
\quad ASSD \(>\)2~mm, \(n\) (\%) & 18 (1.5\%) & -- & -- \\
\quad Component added or removed, \(n\) (\%) & 15 (1.2\%) & -- & -- \\
\botrule
\end{tabular}
\footnotetext{Component-wise metrics include scans whose correction contains that component (616 intrameatal, 546 extrameatal). Of the 619 corrected scans, 15 had a component added or removed. Diameter rows are based on the remaining 533 scans with an extrameatal component, excluding 71 scans that were purely intrameatal in both the model output and the correction. Boundary ASSD is based on the 532 scans with both components in both segmentations. Proportions are of all 1233 scans. ASSD = average symmetric surface distance, DSC = Dice similarity coefficient, HD95 = 95th percentile Hausdorff distance, IQR = interquartile range, RVE = relative volume error, diam.\ = diameter, max.\ = maximum, paral.\ = parallel, perp.\ = perpendicular}
\end{table}

\subsection{Factors associated with manual correction}\label{factors-associated-with-manual-correction}

\subsubsection{Statistical modelling}\label{analysis-structure}

The ICC was 0.571, indicating that differences between patients accounted for the majority of the variance in whether a segmentation needed editing.
The primary model was fitted to 1174 of the 1233 scans for which all predictors were available (Table~\ref{tab:primary}).
Diagnostics showed no violations, and estimates were stable across optimisers.
\begin{table}[!t]
\caption{Odds ratios (OR) of segmentation correction from the primary mixed-effects logistic model and from the same model with tumour composition}\label{tab:primary}%
\setlength\tabcolsep{2pt}%
\begin{tabular}{@{}lrrrr@{}}
\toprule
\multirowcell{2}{Variable} & \multicolumn{2}{c}{Primary model} & \multicolumn{2}{c}{\makecell{Model with \\ tumour composition}} \\
\cmidrule(lr){2-3} \cmidrule(lr){4-5}
 & \multicolumn{1}{c}{OR (95\% CI)} & \multicolumn{1}{c}{\textit{p}} & \multicolumn{1}{c}{OR (95\% CI)} & \multicolumn{1}{c}{\textit{p}} \\
\midrule
\textbf{Kanzaki grade} (ref: 0, intrameatal) &  &  &  &  \\
\quad 1 (\(>\)0--10~mm) & 4.00 (2.16--7.39) & \(<\)0.001 & 3.25 (1.74--6.07) & \(<\)0.001 \\
\quad 2 (\(>\)10--20~mm) & 12.29 (6.31--23.94) & \(<\)0.001 & 6.94 (3.31--14.53) & \(<\)0.001 \\
\quad 3 (\(>\)20--30~mm) & 12.06 (5.05--28.82) & \(<\)0.001 & 5.60 (2.17--14.46) & \(<\)0.001 \\
\quad 4 (\(>\)30--40~mm) & 14.35 (3.84--53.64) & \(<\)0.001 & 6.35 (1.63--24.71) & 0.008 \\
\quad 5 (\(>\)40~mm) & 37.83 (6.29--227.64) & \(<\)0.001 & 13.05 (2.10--81.29) & 0.006 \\
\textbf{Observer} (ref: Observer 1) &  &  &  &  \\
\quad Observer 2 & 0.93 (0.50--1.73) & 0.828 & 0.90 (0.50--1.62) & 0.722 \\
\quad Observer 3 & 0.05 (0.01--0.15) & \(<\)0.001 & 0.04 (0.01--0.13) & \(<\)0.001 \\
\textbf{MRI acquisition type} (ref: 2D) &  &  &  &  \\
\quad 3D & 2.20 (1.14--4.22) & 0.018 & 2.07 (1.09--3.92) & 0.027 \\
\quad Unknown & 1.02 (0.46--2.28) & 0.954 & 1.04 (0.47--2.29) & 0.921 \\
\textbf{Tumour composition} (ref: homogeneous) &  &  &  &  \\
\quad Heterogeneous & -- & -- & 1.82 (1.03--3.19) & 0.038 \\
\quad Cystic & -- & -- & 5.61 (2.32--13.55) & \(<\)0.001 \\
\textbf{Acquisition parameters} &  &  &  &  \\
\quad Slice thickness (per 1~mm) & 1.18 (0.88--1.58) & 0.272 & 1.23 (0.91--1.64) & 0.173 \\
\quad In-plane resolution (per 0.1~mm) & 0.78 (0.68--0.89) & \(<\)0.001 & 0.80 (0.70--0.91) & \(<\)0.001 \\
\quad Number of slices (per 10~slices) & 0.96 (0.90--1.02) & 0.157 & 0.96 (0.91--1.02) & 0.195 \\
\quad Pixel bandwidth (per 100~Hz/pixel) & 0.79 (0.64--0.98) & 0.032 & 0.81 (0.66--1.00) & 0.050 \\
\botrule
\end{tabular}
\footnotetext{Based on 1174 scans from 327 patients; 59 scans lacking pixel bandwidth were excluded. Dashes mark predictors absent from a model. CI = confidence interval}
\end{table}

\subsubsection{Tumour size}\label{tumour-size}

Tumour size was confounded with observer, as Observer~3 reviewed 90.0\% of grade~4 and all grade~5 scans (Cram\'er's \(V = 0.538\)), so the unadjusted correction rate at grade~4 was the same as that at grade~0 (29.0\% each).
After adjustment for observer and acquisition parameters, larger tumours were consistently more likely to require correction than intrameatal tumours, with ORs rising from 4.00 at grade~1 to 37.83 at grade~5 (all \(p < 0.001\); Table~\ref{tab:primary}).
The gradient persisted in both sensitivity analyses: when the model was restricted to grades~0--3 (ORs 4.21, 12.93 and 12.70 at grades~1--3, all \(p < 0.001\)), and when grades~4 and 5, which did not differ (\(p = 0.210\)), were merged.

Frequency and magnitude of correction were inversely related: larger tumours were corrected more often, but among corrected scans the Dice error and \(1 + |\mathrm{RVE}|\) decreased with grade (grade~5: \(\times 0.09\) and \(\times 0.18\) relative to grade~0).
The HD95 did not differ by Kanzaki grade (ratios 0.76--0.97 relative to grade~0, all \(p \geq 0.123\)), which suggests that the corrected boundary errors were of similar absolute size regardless of tumour size.

\subsubsection{Tumour composition}\label{tumour-texture}

\begin{figure}[!t]
  \centering
  \includegraphics[]{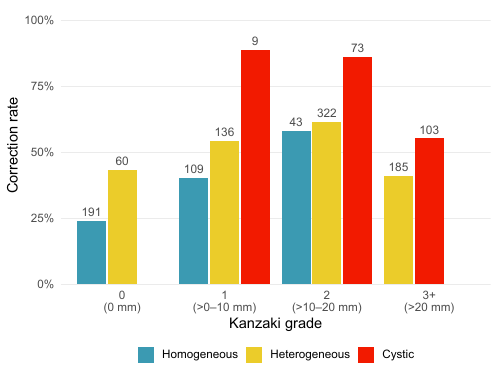}
  \caption{Observed correction rates by tumour composition and Kanzaki grade, with grades~3--5 pooled as 3+. Numbers above the bars give the number of scans. Bars with fewer than five scans are omitted; only one homogeneous tumour was above grade~2 and only one cystic tumour was at grade~0 (not shown in graph)}
  \label{fig:texture_by_grade}
\end{figure}

The tumours were categorised as homogeneous (344 scans, 27.9\%), heterogeneous (703, 57.0\%) and cystic (186, 15.1\%).
Corrections were made in 116 (33.7\%) homogeneous, 374 (53.2\%) heterogeneous and 129 (69.4\%) cystic tumours.
Homogeneous tumours were almost entirely restricted to grades~0--2, whereas heterogeneous and cystic tumours were larger (Fig.~\ref{fig:texture_by_grade}).

Composition remained associated with correction after adjustment for tumour size, observer and all acquisition parameters (heterogeneous OR 1.82, 95\% CI 1.03--3.19; cystic OR 5.61, 95\% CI 2.32--13.55; Table~\ref{tab:primary}).
The tumour-size ORs attenuated once composition was included, more so at higher grades (from 4.00 to 3.25 at grade~1, from 37.83 to 13.05 at grade~5).
This is consistent with the overlap between composition and size: 16 of the 28 grade~5 scans (57.1\%) were cystic, against 15.1\% in the overall cohort.
Composition and size are therefore distinct but not fully separable at the upper grades, so we report both models.

\subsubsection{Acquisition parameters}\label{acquisition-parameters}

Coarser in-plane resolution was associated with lower odds of correction and 3D acquisition with higher odds, whereas higher pixel bandwidth was associated with lower odds of correction, only marginally once composition was included (\(p = 0.050\)), and slice thickness and the number of slices were not associated with correction (Table~\ref{tab:primary}).
Among corrected scans, corrections were larger on thicker slices (Dice error \(\times 1.38\) per 1~mm, 95\% CI 1.17--1.62, \(p < 0.001\); \(1 + |\mathrm{RVE}|\) \(\times 1.22\) per 1~mm, 95\% CI 1.08--1.37, \(p = 0.002\)) and on 3D acquisitions (Dice error \(\times 1.44\), 95\% CI 1.03--2.01, \(p = 0.033\)); none of the other acquisition parameters was associated with the magnitude of the correction.

\section{Discussion}\label{discussion}

We evaluated a VS segmentation model on 1233 longitudinal scans of 339 patients from 30 hospitals, acquired between 2004 and 2025.
Overall, 50.2\% of scans were corrected, at a mean of 2.25~minutes per scan for observer review and correction and a median of 40~seconds for radiologist verification, against previously reported manual segmentation times of under 2 to more than 20~minutes per scan~\citep{kujawaDeepLearningAutomatic2024}.
In a recent human-in-the-loop annotation study, correcting the model output took a median of 72~seconds against 86~seconds for full manual annotation~\citep{wijethilakeLongitudinalVestibularSchwannoma2026}.
Our mean of 135~seconds per scan was longer than both, but not directly comparable: it included scans accepted without correction and was derived from session totals rather than measured per scan.
Only 21.1\% of scans needed medium or major corrections (6.1\% major), and clinically significant changes in volume, maximum diameter or component boundary each occurred in at most 3.3\% of scans.
Together, these findings indicate that corrections predominantly refined the contour rather than adding or removing tumour areas.
This pattern of frequent but mostly small edits agrees with real-world analyses of deep learning contours in radiotherapy~\citep{brouwerAssessmentManualAdjustment2020,vaassenRealworldAnalysisManual2022}.

Several tumour and scan characteristics were associated with correction.
Cystic tumours appeared more difficult to segment on ceT1, possibly because of their convoluted shape, multiple adjacent fluid-filled cavities and variable rim enhancement (Fig.~\ref{fig:error_types}j--l).
Larger tumours were also more likely to be corrected than intrameatal tumours, at every Kanzaki grade.
Their corrections were, however, smaller relative to tumour volume, which is partly expected, as RVE decrease with volume for a boundary error of a given size.
The associations with finer in-plane resolution and 3D acquisition may reflect an opportunity for correction rather than the difficulty of segmentation.
Higher resolution gives the observer more detail to correct, whereas lower resolution may mask minor deviations.
This may also explain why 3D acquisition was associated with both higher odds of correction and larger corrections.
Thicker slices, in contrast, were associated with larger corrections but not with higher odds of correction, possibly because partial volume effects blur the boundary between slices.
Whole-tumour accuracy does not guarantee a correct intrameatal--extrameatal boundary, which matters clinically since extrameatal progression typically affects management decisions~\citep{carlsonVestibularSchwannomas2021,goldbrunnerEANOGuidelineDiagnosis2020}.
Boundary errors occurred even when the whole tumour was correct, mostly where the IAC was widened or eroded.
DSC should therefore be complemented by component-wise and boundary-focused measures.

This study has several limitations.
First, this retrospective analysis cannot show how clinicians interact with the model in a live clinical workflow.
Second, our analysis primarily relied on segmentation of ceT1 scans, while hrT2 scans are also common in clinical practice.
Since intrameatal tumours that fill the entire IAC are considerably harder to see on hrT2 scans and cystic components are more clearly visible, our results may not transfer directly to that sequence.
Furthermore, we did not evaluate segmentation consistency across consecutive scans, which matters for growth assessment.
Finally, the corrections may be subject to observer bias, which the senior radiologist review only partly mitigates: it was blinded to correction status and observer, but covered only a 10\% subset.
Observer~3 reviewed most large tumours, so tumour size and observer were partly confounded.
Because each patient was reviewed by a single observer, we could not assess inter-observer agreement on the need for correction and the severity grade.
The differing correction rates across observers, which may reflect their backgrounds and experience, suggest that no single definition of an `acceptable' segmentation captures clinical practice.

Deliberately including difficult cases in the training set could improve the recognition of atypical shapes, and training the model to segment cysts as a separate label could improve overall performance.
Adding the hrT2 sequence as an input may also improve accuracy, given its finer delineation of cystic boundaries.
As future work, we propose a flagging tool that incorporates tumour and scan characteristics to automatically highlight scans that require manual correction.

To conclude, on a multi-centre longitudinal dataset the automated VS segmentation model showed potential as a clinical support tool under human review, with a median correction magnitude of 3.7\% of the tumour volume and a mean review and editing time of 2.25~minutes per scan.
We showed that cystic composition and tumour size were most strongly associated with correction.
These findings characterise the failure modes of the segmentation model and can inform the integration of automated VS segmentation into clinical workflows.

\backmatter

\section*{Statements and Declarations}

\subsection*{Funding}\label{funding}
This work was supported by The Hanarth Fonds (project MLSCHWAN).

\subsection*{Competing interests}\label{competing-interests}
The authors declare no competing interests.

\subsection*{Ethics approval}\label{ethics-approval}
The study was conducted according to the Declaration of Helsinki and approved by the Medical Research Ethics Committee Leiden The Hague Delft (protocol G19.115), which granted a waiver of informed consent, as obtaining written informed consent was not reasonably feasible.

\subsection*{Author contributions}\label{contributions}
Conceptualization: all; Methodology: all; Formal analysis: Y.M.; Data curation: Y.M., L.N., N.P.d.B.; Writing -- original draft: Y.M.; Writing -- review \& editing: all; Supervision: M.S., B.M.V.; Funding acquisition: M.S., B.M.V., E.F.H.

\bibliography{bibliography}

\end{document}